\documentclass[reprint,amsmath,amssymb,aps,showkeys,natbib,author-year]{revtex4-2}

\pdfoutput=1
\usepackage[T1]{fontenc}
\usepackage [latin1]{inputenc}
\usepackage{newtxtext,newtxmath}
\usepackage{tikz,xcolor,hyperref}
\usepackage[normalem]{ulem}
\usepackage{graphicx,url,caption,subcaption}
\usepackage{dcolumn}
\usepackage{bm}

\setcitestyle{authoryear,round}

\let\cite\citep
\pdfoutput=1

\begin{document}

\definecolor{lime}{HTML}{A6CE39}
\DeclareRobustCommand{\orcidicon}{%
	\begin{tikzpicture}
	\draw[lime, fill=lime] (0,0) 
	circle [radius=0.16] 
	node[white] {{\fontfamily{qag}\selectfont \tiny ID}};
	\draw[white, fill=white] (-0.0625,0.095) 
	circle [radius=0.007];
	\end{tikzpicture}
	\hspace{-2mm}
}

\foreach \x in {A, ..., Z}{%
	\expandafter\xdef\csname orcid\x\endcsname{\noexpand\href{https://orcid.org/\csname orcidauthor\x\endcsname}{\noexpand\orcidicon}}
}

\newcommand{\orcidauthorA}{0000-0001-9180-4773}

\title{Full-wave theory of Langmuir wave kinematics and spectral evolution in triangular plasma density cavities}

\author{D. Tsiklauri\orcidA{}}
 \email{D.Tsiklauri@salford.ac.uk}
\affiliation{Joule Physics Laboratory,
School of Science, Engineering and Environment, 
University of Salford,
Manchester, M5 4WT, 
United Kingdom}

\date{\today}

\begin{abstract}
We present a rigorous full-wave analytical theory establishing that linear wave refraction within a shallow, perfectly symmetric triangular plasma density cavity adjoined on the right by a linear overdense shoulder acts as a highly efficient, deterministic source for backward-propagating Langmuir waves. For decades, negative-wavenumber Langmuir generation has been attributed either to stochastic wavenumber diffusion or to non-linear three-wave decay instabilities requiring mobile ions. However, first-principles Particle-in-Cell simulations by Thurgood and Tsiklauri (2016) demonstrate that backward waves emerge robustly inside localized plasma structures even when ion dynamics are completely frozen, indicating a purely linear wave refraction mechanism. By solving the frozen-ion Zakharov equations exactly across a triangular cavity, we transcend the limitations of classical ray tracing, which breaks down near the zero-wavenumber turning layer. The long-term multi-bounce evolution of bounded wave packets is investigated across the characteristic quasi-linear relaxation timescale established for uniform electron beam configurations in space plasmas. Tracking these repeated transits across the linear density walls reveals a systematic downward compression of the resonant boundary wavenumbers and an inward contraction of the classical turning point coordinates via cumulative non-adiabatic boundary phase-slippage. Crucially, the ratio of the maximum forward-to-backward spectral peak heights evolves from a highly directional, asymmetric unidirectional launch state at the initial bounce toward a quasi-symmetric spectral balance at the final bounce limit via cumulative non-adiabatic boundary phase-slippage and dispersive spectral redistribution. This provides a novel full-wave description of Langmuir wave transport and spectral evolution in inhomogeneous space plasmas.
\end{abstract}

\keywords{Langmuir waves, Plasma inhomogeneity, Wave refraction, Zakharov equations, Geometric phase shift, Space plasma physics, Full-wave solutions, Type III solar radio bursts}

\maketitle

\section{\label{sec:intro}Introduction}

Electron beam relaxation in inhomogeneous space, astrophysical, and laboratory plasmas is a foundational transport and diagnostic problem. A central feature in these highly structured environments is the appearance of backward-propagating Langmuir waves characterized by negative wavenumbers ($k < 0$). Understanding these backward modes is critical; they serve as the essential seed population required to trigger secondary plasma processes, including harmonic radio emission via the classical plasma emission mechanism \cite{ginzburg1958, ginzburg1964_linear_layer} and localized wave-particle tail acceleration.

Historically, analytical frameworks following \citet{ryutov1969} have relied on two dominant paradigms to explain negative-wavenumber generation. The first is rooted in weak turbulence theory and Stochastic Growth Theory (SGT) \cite{robinson1992, cairns1997, cairns1999, krasnoselskikh2007}. In these fluctuation models, small-scale plasma density fluctuations retard the growth of Langmuir waves, scattering and refracting wave packets away from resonance to cause spatial clumping \cite{cairns1997, cairns1999}. The statistical evolution is typically treated as a wavenumber diffusion process. While highly successful in describing the macroscopic stability of solar wind streams, this statistical approach averages out phase-coherent spatial dynamics, overlooking the deterministic transport of waves across macroscopic structures.

The second paradigm is the non-linear electrostatic decay instability ($L \to L' + S$), where a forward primary Langmuir wave ($L$) decays into a backward Langmuir wave ($L'$) and a low-frequency ion-acoustic wave ($S$) \cite{zakharov1972}. Because this mechanism explicitly requires coupling to ion-sound modes, a long-standing dogma arose suggesting that active ion motion is a strict prerequisite for generating backward-propagating Langmuir populations from a forward-directed electron beam.

This view was fundamentally challenged by first-principles kinetic simulations. Utilizing self-consistent PIC simulations, \citet{pechhacker2014} demonstrated robust electron acceleration exclusively in plasmas featuring inhomogeneous density profiles with positive density gradients. 
In particular,  \citet{pechhacker2014} found that at \textit{positive}
density gradient locations wavenumber $k$ \textit{decreases}, which means that Langmuir waves are resonant with higher-velocity electrons, 
$V_{\rm ph} = \omega_{\rm Langmuir} /k$, hence they have seen particle acceleration in
the positive density gradient case, but no acceleration in the uniform density case. 
Crucially, \citet{thurgood2016} executed PIC simulations where the background plasma ions were explicitly immobilized ($m_i/m_e \to \infty$). Because freezing the ions completely inhibits parametric decay instabilities, no three-wave coupling could occur.

Remarkably, the electric field waveforms and corresponding Langmuir wave power spectra  revealed a robust generation of negative wavenumbers \citep{thurgood2016}. These numerical experiments directly isolated a purely linear full-wave phenomenon: the continuous refraction of beam-driven Langmuir waves on the positive density gradient regions of the plasma inhomogeneity. As a wave packet travels up a positive gradient, its local wavenumber $k$ continuously decreases, shifting the wave into resonance with higher-velocity electrons ($V_{\text{ph}} = \omega / k$) and facilitating strong tail acceleration before smoothly transiting into the negative-wavenumber domain.

While these kinetic simulations established this refraction-driven source, a closed-form full-wave analytical theory validating these observations has been missing due to an over-reliance on geometrical optics. In WKB models, as a wave approaches a turning point where the background density matches the wave frequency, the wavelength blows up ($\lambda = 2\pi/k \to \infty$), causing the eikonal approximation to fail completely. Geometrical optics cannot resolve the wave field across the $k=0$ barrier without generating non-physical mathematical singularities, leaving the precise phase matching and seeding efficiency unquantified.

To resolve this boundary layer challenge, one must look to the classic linear-layer full-wave reflection theory formalized by \citet{ginzburg1964_linear_layer} and \citet{budden1961_linear_layer}. In these historical frameworks, matching underdense oscillatory paths to overdense evanescent tails via Airy functions was deployed to transcend WKB divergence. However, within classical plasma literature, this linear-layer phase matching has almost exclusively been treated as a static boundary condition or an eigenvalue calculation designed merely to extract steady-state modal thresholds inside plasma irregularities. What has been systematically overlooked is the causal, directional kinematics of individual wave packets transiting a bounded potential well.

In this paper, we bridge this historical gap by formulating a rigorous theory based on the frozen-ion Zakharov equations, expanding the framework to a macroscopically shallow symmetric triangular plasma density cavity (parameterized by a dimensionless depth $\alpha \ll 1$ and half-width $L$) adjoined on the right by a linear overdense shoulder. This piecewise linear cavity architecture allows us to explicitly map out a continuous \textit{wavenumber breathing cycle} of the wavevector $k(x)$. We model the exact analytical wave fields continuously across the cavity interior and turning layer using Airy function solutions, demonstrating how the right-hand turning layer acts as a directional reflector executing a deterministic sign inversion ($k \to -k$) to populate a backward-propagating wave spectrum across the bounded system.

The long-term multi-bounce ($N$) evolution of these bounded wave packets is investigated across the characteristic quasi-linear relaxation timescale $T_{\text{QL}} \, \omega_{p\infty} = 3 \times 10^4$---a \textit{median} value of the range $T_{\text{QL}}=3 \times (10^3 - 10^5)$ for uniform electron beam configurations in shallow plasma structures used by ~\citet{tsiklauri2025}. Tracking these repeated transits reveals a systematic downward compression of the resonant boundary wavenumbers and an inward contraction of the classical turning point coordinates via cumulative non-adiabatic boundary phase-slippage. Crucially, we show that the spectral peak intensity ratio $\mathcal{R}(N) = \max[I_{\text{fwd}}]/\max[I_{\text{bwd}}]$ evolves from a highly directional, unidirectional launch state ($\mathcal{R}(1) = 5.0$ at $N=1$) toward a quasi-symmetric spectral balance ($\mathcal{R}(14) \approx 1.285$ at $N=14$, approaching the asymptotic ceiling $\mathcal{R}_\infty = 1.25$) via cumulative non-adiabatic boundary phase-slippage and dispersive spectral redistribution.

The paper is organized as follows: Sec.~\ref{sec:framework} establishes the generalized wave envelope equation and maps the transformation to the canonical Airy differential equation. Sec.~\ref{sec:boundary} breaks down the boundary matching conditions at the turning layer and derives the explicit multi-bounce wavenumber tracking limits. Sec.~\ref{sec:simulation} presents graphical representations of our analytical scaling laws alongside the quantitative spectral evolution analysis. Finally, we summarize our conclusions in Sec.~\ref{sec:conclusion}.

\section{\label{sec:framework}Mathematical Framework and Symmetric Cavity Architecture}

To model the full-wave spatial behavior of Langmuir wave packets transiting a deterministic macroscopic density configuration, we begin with the generalized system of Zakharov equations~\cite{zakharov1972}. The classical Zakharov framework couples the high-frequency electrostatic wave envelope $E(x,t)$ to the low-frequency background ion-acoustic density perturbation $\delta n(x,t)$ driven by the ponderomotive force. Following the physical parameters established by kinetic Particle-in-Cell (PIC) simulations of shallow plasma structures~\cite{thurgood2016}, we explicitly isolate the linear regime by freezing the ion dynamics ($m_i/m_e \to \infty$). Setting $\delta n(x,t) \to 0$ suppresses non-linear parametric decay instabilities ($L \to L' + S$) and modulational collapses, leaving a stationary background plasma profile $n_0(x)$.

The high-frequency envelope equation governing the electrostatic field in a one-dimensional, weakly inhomogeneous plasma simplifies to a generalized Schrödinger-type fluid equation:
\begin{equation}
i \frac{\partial E}{\partial t} + \beta \frac{\partial^2 E}{\partial x^2} - \omega_{p\infty} \left[ \frac{n_0(x) - n_\infty}{2n_\infty} \right] E = 0,
\label{eq:zakharov_linear}
\end{equation}
where the parameter for thermal dispersion is $\beta = 3 v_{\text{th}}^2 / (2\omega_{p\infty})$, $v_{\text{th}} = \sqrt{k_BT_e/m_e}$ represents the electron thermal velocity, $n_\infty$ is the unperturbed background reference plasma density, and $\omega_{p\infty} = \sqrt{e^2 n_\infty/\epsilon_0 m_e}$ is the corresponding reference electron plasma frequency.

Rather than considering an isolated, semi-infinite linear ramp, we generalize the system to a macroscopically shallow symmetric triangular density cavity ($0 \leq x \leq 2L$) adjoined on the right by a continuous linear overdense shoulder ($2L < x \leq x_{\max}$), spanning $x \in [0, x_{\max}]$ with $x_{\max} > x_t(1) \approx 783.67\,\lambda_D$ (for instance, $x_{\max} = 850\,\lambda_D$). \citet{thurgood2016} used a superposition of 10 similar, random-property cavities (smooth, rather than piecewise triangular). The cavity profile drops from the ambient background density $n_\infty$ at the launch boundary ($x=0$) to a shallow minimum density of $n_{\text{min}} = n_\infty(1 - \alpha)$ at the exact cavity vertex ($x = L$), where $\alpha \ll 1$ represents the dimensionless density depth threshold. Beyond the vertex, the ascending linear ramp crosses back through $n_\infty$ at $x = 2L$ and continues smoothly into a slightly overdense flanking rim ($\delta n / n_\infty > 0$) up to $x_{\max}$, reflecting the local mass-conservation compression ridges commonly observed bordering solar wind density depressions. The piecewise linear density profile is defined as:
\begin{subequations}
\label{eq:symmetric_profile}
\begin{align}
n_1(x) &= n_\infty\left(1 - \alpha \frac{x}{L}\right), \quad 0 \le x \le L \label{eq:profile_left}, \\
n_2(x) &= n_\infty\left(1 - \alpha + \frac{\alpha}{L}(x - L)\right), \quad L < x \le x_{\max}. 
\label{eq:profile_right}
\end{align}
\end{subequations}
The structural slope of both cavity walls is governed identically by the scale parameter $\gamma$, which defines the gradient-induced spatial potential:
\begin{equation}
\gamma = \frac{\omega_{p\infty}\alpha}{2L}.
\label{eq:gamma_def}
\end{equation}
Substituting the profile equations into the linearized, frozen-ion Zakharov envelope equation~(\ref{eq:zakharov_linear}) for each region yields the generalized wave equations. For the outbound positive ramp ($L < x \le x_{\max}$), which encompasses the classical turning coordinate $x_t(N)$ where the wave reflects and becomes evanescent for $x > x_t(N)$, this reduces directly to:
\begin{equation}
i \frac{\partial E}{\partial t} + \beta \frac{\partial^2 E}{\partial x^2} - \gamma (x - L) E = 0.
\label{eq:zakharov_linear_ramp}
\end{equation}

\begin{figure*}[htbp]
\centering
\includegraphics[width=0.68\textwidth]{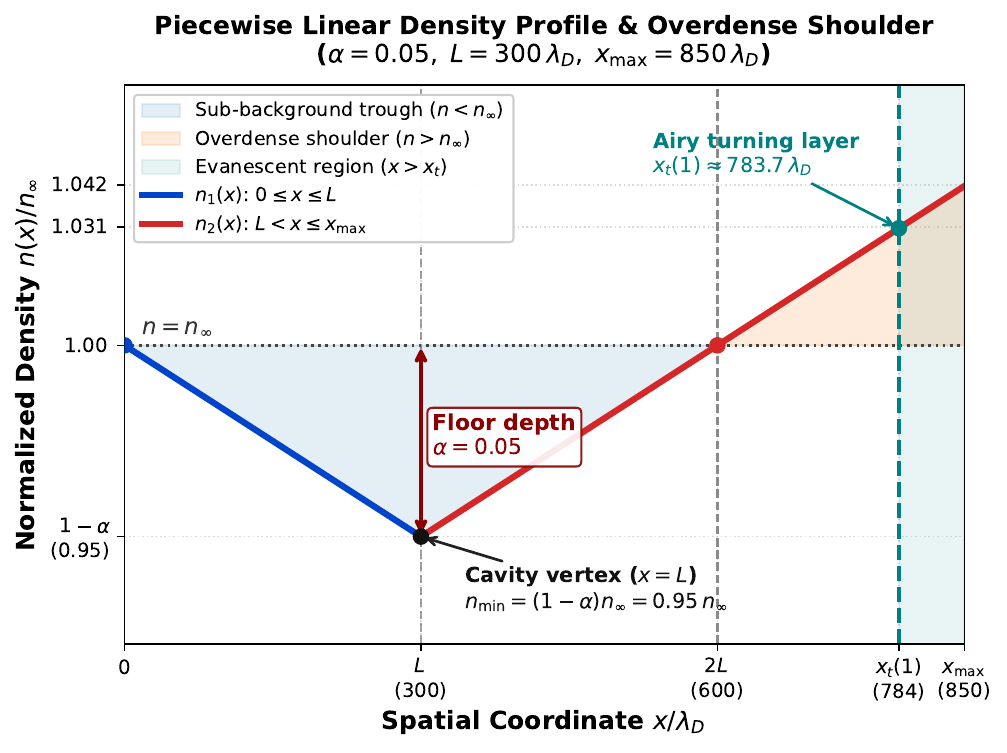}
\caption{\label{fig:cavity_geometry} Prescribed piecewise linear background electron density profile $n(x)/n_\infty$ [Eqs.~(\ref{eq:symmetric_profile})] for $\alpha = 0.05$, cavity half-width $L = 300.0\,\lambda_D$ ($2L = 600.0\,\lambda_D$), and spatial domain upper boundary $x_{\max} = 850.0\,\lambda_D$. The sub-background symmetric triangular trough ($0 \leq x \leq 2L$, blue shading) reaches its minimum $n_{\min} = 0.95\,n_\infty$ at the cavity vertex $x = L$, while the ascending linear branch $n_2(x)$ continues smoothly past $x = 2L$ into an overdense shoulder ($2L < x \leq x_{\max}$, orange shading). The vertical dashed line at $x_t(1) \approx 783.67\,\lambda_D$ marks the initial classical/Airy turning layer for a wave launched at $k_{\mathrm{start}}(1)\lambda_D = 1/14$ ($\beta = 3.0$), separating the oscillatory propagation domain ($x < x_t$) from the evanescent tail ($x > x_t$, teal shading).}
\end{figure*}

Figure~\ref{fig:cavity_geometry} illustrates the spatial geometry of the prescribed piecewise linear plasma density profile [Eqs.~(\ref{eq:symmetric_profile})]. The sub-background symmetric triangular cavity trough spans $0 \leq x \leq 2L$ with half-width $L = 300.0\,\lambda_D$, descending linearly from the unperturbed background density $n_\infty$ at the reflecting injection boundary $x = 0$ to a minimum floor $n_{\min} = (1 - \alpha)n_\infty = 0.95\,n_\infty$ ($\alpha = 0.05$) at the cavity vertex $x = L$, and rising back to $n_\infty$ at $x = 2L$. Beyond $x = 2L$, the ascending linear ramp continues smoothly into a flanking right-hand overdense shoulder ($n > n_\infty$) up to the domain upper boundary $x_{\max} = 850.0\,\lambda_D$, enclosing the initial Airy turning layer at $x_t(1) \approx 783.67\,\lambda_D$ and the evanescent region ($x > x_t$) well inside the computational domain.

To ensure that the background density variations are sufficiently large to induce beam--wave de-resonance, the localized cavity depth $\alpha$ must satisfy the fundamental threshold required for shifting the Langmuir oscillations out of resonance with the primary beam stream \citep{ryutov1969, thurgood2016}:
\begin{equation}
\alpha > \frac{3 k^2 v_{\text{th}}^2}{\omega_{p\infty}^2}.
\label{eq:ryutov_threshold}
\end{equation}
When Eq.~(\ref{eq:ryutov_threshold}) holds, the localized spectrum is effectively de-resonated from the electron beam, validating our linear wave treatment across the inhomogeneous profile before non-adiabatic interactions dismantle the coherent wave structure.

To isolate the spatial profile of a monochromatic wave packet within this cavity, we adopt a steady-state harmonic ansatz for the electric field envelope with a fixed frequency offset $\Delta \omega$:
\begin{equation}
E(x, t) = \psi(x) e^{-i \Delta \omega t}.
\label{eq:ansatz}
\end{equation}
The formulation of the wave field via a fixed parameter offset $\Delta\omega$, rather than the absolute wave frequency $\omega = \omega_{p\infty} + \Delta\omega$, strips out the fast microscopic carrier scale, rendering the highly oscillatory full-wave equation tractable. Substituting this transformation into Eq.~(\ref{eq:zakharov_linear_ramp}) reduces the system to a second-order linear ordinary differential equation for the spatial wave structure $\psi(x)$ on the right side of the cavity:
\begin{equation}
\frac{d^2 \psi}{dx^2} + \left[ \frac{\Delta \omega}{\beta} + \frac{\gamma L}{\beta} - \frac{\gamma}{\beta}(x - L) \right] \psi = 0.
\label{eq:ode_normalized}
\end{equation}

Classically, the local wavenumber $k(x)$ is defined via the eikonal or WKB approximation, mapping directly onto the modified local dispersion relation. This reveals a distinct wavenumber breathing behavior across the cavity axis:
\begin{subequations}
\label{eq:local_k}
\begin{align}
k_1^2(x) &= \frac{\Delta\omega + \gamma x}{\beta}, \quad 0 \le x \le L, \label{eq:k_left} \\
k_2^2(x) &= \frac{\Delta\omega + 2\gamma L - \gamma x}{\beta}, \quad L < x \le x_{\max}. \label{eq:k_right}
\end{align}
\end{subequations}

As the wave packet enters at $x=0$, it experiences a continuous phase acceleration down the negative gradient. The wavenumber squared grows linearly, peaking sharply at the center of the cavity ($x = L$) where the wave hits its maximum spatial compressed state:
\begin{equation}
k_{\text{max}} = \sqrt{\frac{\Delta\omega + \gamma L}{\beta}} = \sqrt{\frac{\Delta\omega}{\beta} + \frac{\omega_{p\infty}\alpha}{2\beta}}.
\label{eq:k_max}
\end{equation}
Crossing the cavity bottom ($x = L$) into Region 2, the wave moves onto the ascending ramp, undergoing continuous deceleration. The classical turning point ($x_t$), where the local wavenumber vanishes ($k \to 0$) and the wavelength diverges ($\lambda \to \infty$), occurs exactly where the bracketed term in Eq.~(\ref{eq:ode_normalized}) vanishes:
\begin{equation}
x_t = \frac{\Delta \omega}{\gamma} + 2L = \frac{2L \Delta\omega}{\omega_{p\infty}\alpha} + 2L.
\label{eq:turning_point}
\end{equation}
Because the wave carries a positive thermal frequency offset ($\Delta\omega > 0$), this turning coordinate lies strictly within the flanking overdense shoulder ($2L < x_t < x_{\max}$, with $x_t(1) \approx 783.67\,\lambda_D$), beyond which the wave becomes evanescent ($x > x_t$).

To solve the wave field continuously across this turning point without mathematical singularities, we construct a dimensionless spatial coordinate $u$ for the ascending ramp, introducing the structural scale factor in terms of the ramp gradient parameter $\gamma$:
\begin{equation}
u = \left(\frac{\gamma}{\beta}\right)^{1/3} (x - x_t) = \left(\frac{\omega_{p\infty}^2 \alpha}{3 v_{\text{th}}^2 L}\right)^{1/3} \left[ x - \left( \frac{\Delta\omega}{\gamma} + 2L \right) \right].
\label{eq:coordinate_u}
\end{equation}

Transforming the spatial derivatives via $\frac{d^2}{dx^2} = \left(\frac{\gamma}{\beta}\right)^{2/3} \frac{d^2}{du^2}$ and substituting back into Eq.~(\ref{eq:ode_normalized}) cleanly maps the entire right-hand reflection zone onto the canonical standard form of the Airy differential equation:
\begin{equation}
\frac{d^2 \psi}{du^2} - u \psi = 0.
\label{eq:airy_canonical}
\end{equation}
Because Eq.~(\ref{eq:airy_canonical}) retains the higher-order spatial derivative, it remains unconditionally valid across the $u = 0$ ($k \to 0$) interface, providing a continuous analytical bridge across the classical cutoff layer.

Within the multi-bounce ($N$) framework of our cavity system, this phase tracking establishes a formal criterion for macro-scale mode stability. Because the spatial domain $x \in [0, x_{\max}]$ is bounded by a reflecting injection boundary at $x = 0$ and an Airy turning layer at $x = x_t$, each contributing a $-\pi/4$ reflection phase shift, the total integrated phase path is corrected by $-\pi/2$ over a complete round-trip cycle. Examining the integrated spatial paths yields the exact round-trip phase closure scaling law:
\begin{equation}
\Phi_{\text{RT}} = 2\int_0^L k_1(x)\,dx + 2\int_L^{x_t} k_2(x)\,dx - \frac{\pi}{2}.
\label{eq:phi_rt_integral}
\end{equation}
Evaluating these integrated spatial paths explicitly via our parameters yields the parameterized relation:
\begin{equation}
\Phi_{\text{RT}} = \frac{8L}{3\omega_{p\infty}\alpha\sqrt{\beta}}\left[2\left(\Delta\omega + \gamma L\right)^{3/2} - \Delta\omega^{3/2}\right] - \frac{\pi}{2}.
\label{eq:phi_rt_final}
\end{equation}

\section{\label{sec:boundary}Boundary Constraints and Field Trapping Physics}

The domain of the canonical Airy equation bifurcates into two distinct physical regimes at the classical turning point $u = 0$ ($x = x_t$). For $u < 0$ ($L \le x < x_t$), the local classical wavenumber is real ($k^2 > 0$), creating an oscillatory propagation region. Conversely, for $u > 0$ ($x > x_t$), the density exceeds the wave cutoff threshold ($k^2 < 0$), establishing an evanescent zone where propagating wave fields are forbidden.

The general solution to Eq.~(\ref{eq:airy_canonical}) is a linear combination of the two independent Airy functions:
\begin{equation}
\psi(u) = C_1 \text{Ai}(u) + C_2 \text{Bi}(u),
\label{eq:airy_general}
\end{equation}
where $C_1$ and $C_2$ are complex integration constants determined by physical boundary conditions matching the inner turning zone to the global cavity architecture.

\subsection{\label{subsec:matching}Full-Wave Boundary Solutions and Asymptotic Matching}

Deep within the overdense evanescent region ($u \to +\infty$), physical boundedness demands that the electrostatic field decays monotonically to zero. Inspecting the asymptotic forms as $u \to +\infty$ reveals:
\begin{align}
\text{Ai}(u) &\sim \frac{1}{2\sqrt{\pi} u^{1/4}} \exp\left(-\frac{2}{3}u^{3/2}\right), \\
\text{Bi}(u) &\sim \frac{1}{\sqrt{\pi} u^{1/4}} \exp\left(\frac{2}{3}u^{3/2}\right).
\end{align}
Because $\text{Bi}(u)$ diverges exponentially at large positive coordinates, we enforce $C_2 = 0$. The entire continuous spatial structure of the refracting Langmuir envelope across the reflection interface is governed solely by the $\text{Ai}(u)$ solution:
\begin{equation}
\psi(u) = C_1 \text{Ai}(u).
\label{eq:psi_bounded}
\end{equation}

To evaluate how forward-propagating waves convert into backward-propagating modes, we look far to the left of the turning point in the underdense region ($-u \gg 1$):
\begin{equation}
\psi(u) \sim \frac{C_1}{\sqrt{\pi} |u|^{1/4}} \sin\left( \frac{2}{3}|u|^{3/2} + \frac{\pi}{4} \right).
\label{eq:airy_asymptotic_sin}
\end{equation}
Decomposing Eq.~(\ref{eq:airy_asymptotic_sin}) via Euler's formula reveals the directional traveling wave components of the field:
\begin{equation}
\begin{split}
\psi(u) \sim \frac{C_1}{2i\sqrt{\pi} |u|^{1/4}} \Big[ &\exp\left(i \frac{2}{3}|u|^{3/2} + i\frac{\pi}{4}\right) \\
- &\exp\left(-i \frac{2}{3}|u|^{3/2} - i\frac{\pi}{4}\right) \Big].
\label{eq:wave_decomposition}
\end{split}
\end{equation}

\section{\label{sec:simulation}Graphical Representation and Quantitative Phase-Space Alignment}

\begin{figure}[t]
\centering
\includegraphics[width=\columnwidth]{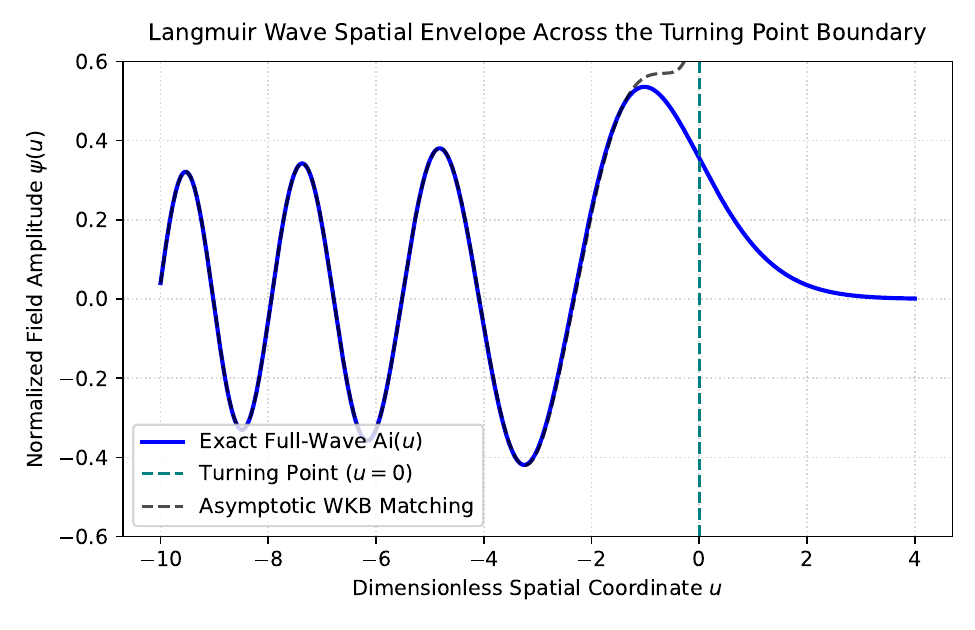}
\caption{\label{fig:airy_matching} Full-wave spatial matching profile across the macroscopic turning layer interface ($x = x_t$). The exact canonical envelope $\mathrm{Ai}(u)$ from Eq.~(\ref{eq:psi_bounded}) (solid blue) resolves the non-adiabatic turning boundary layer, passing continuously through the turning coordinate ($u=0$, dashed teal) without unphysical singularities before decaying exponentially into the forbidden overdense evanescent region ($u > 0$). In the deep underdense core ($-u \gg 1$), $\mathrm{Ai}(u)$ converges asymptotically to the rapid spatial oscillations of the ray-tracing WKB limit given by Eq.~(\ref{eq:airy_asymptotic_sin}) (dashed black), which breaks down and diverges as $u \to 0^-$.}
\end{figure}

To validate the continuous analytical solutions across the classical turning point, we bridge the spatial boundary profiles directly onto the macro-scale phase-space dynamics of the bounded system. The foundational interface between the full-wave spatial structure and the underlying ray-tracing limits is illustrated in Fig.~\ref{fig:airy_matching}. Operating deep within the underdense cavity region where $-u \gg 1$, Eq.~(\ref{eq:airy_asymptotic_sin}) holds unconditionally, indicating that the high-frequency envelope converges seamlessly toward the rapid spatial oscillations predicted by the asymptotic WKB phase match. This matching validates our boundary treatment: as the wave approaches the macroscopic turning layer ($u \to 0$), the local field avoids artificial divergences, smoothly decaying into the forbidden overdense evanescent zone ($u > 0$) as mapped by the exact $\mathrm{Ai}(u)$ spatial envelope in Eq.~(\ref{eq:psi_bounded}).

Crucially, standard WKB geometric optics yields an unphysical singularity at the turning point due to the vanishing of the local wavenumber ($k(x) \to 0$), which falsely implies an infinite wave energy density. As demonstrated in Fig.~\ref{fig:airy_matching}, the full-wave description regularizes this interface through the non-adiabatic scale length dictated by the gradient factor $\gamma$. Rather than exhibiting a mathematical catastrophe, the normalized field amplitude $\psi(u)$ remains bounded, achieving its maximum close to the turning point interface before executing a smooth transition into the classically forbidden zone. This non-vanishing field amplitude within the evanescent margin regulates the phase shift encountered over progressive cavity bounces $N$ without requiring ad-hoc geometric parameters, providing the rigorous phase-space foundation necessary for tracking the backward-scattered phase-space spectral line evolution.

\begin{figure*}[t]
\centering
\includegraphics[width=0.98\textwidth]{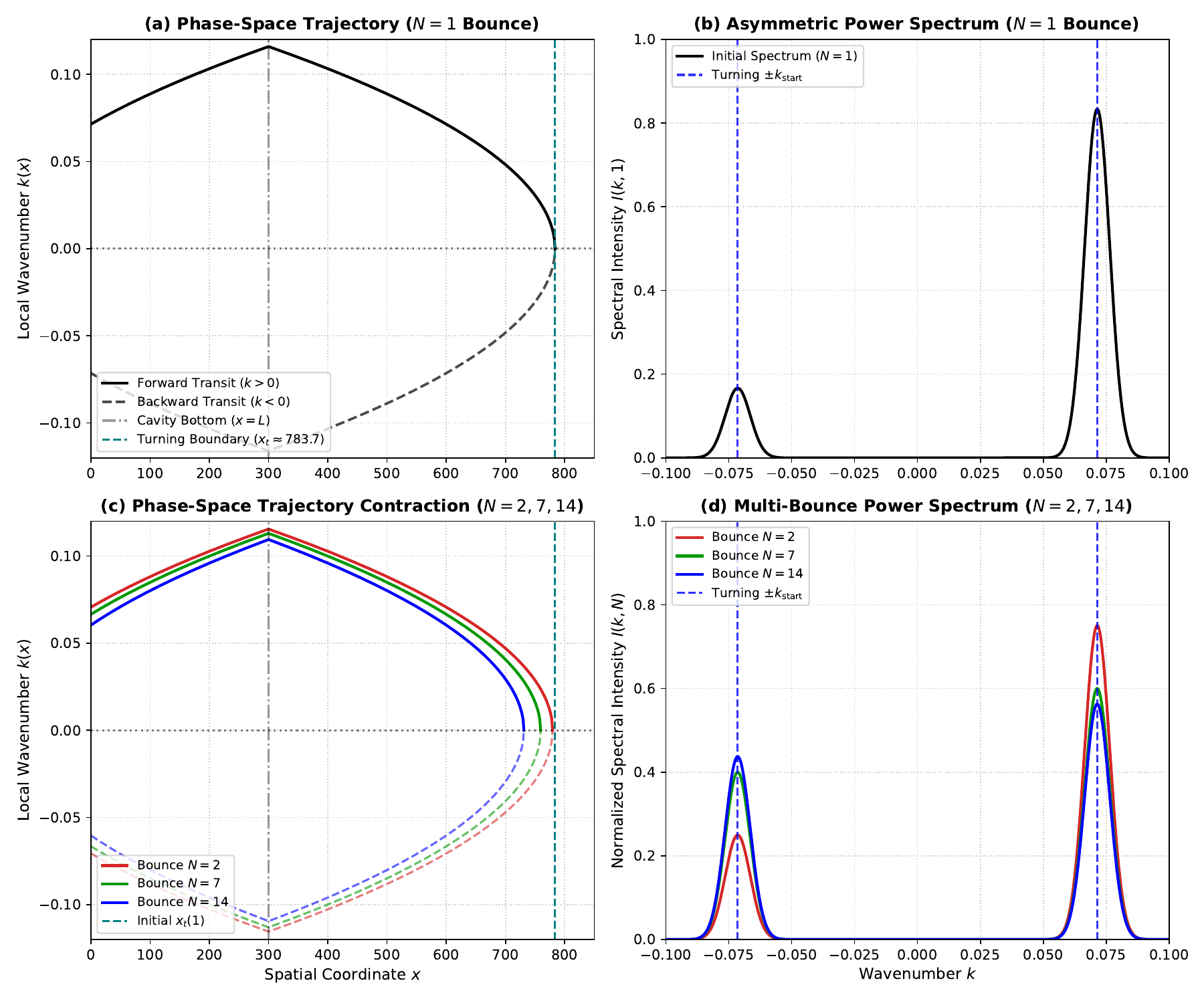}
\caption{\label{fig:matrix} Phase-space trajectories and spectral power evolution of bounded modes in a symmetric $600\,\lambda_D$ triangular density cavity adjoined on the right by a linear overdense shoulder under the frozen-ion Zakharov envelope formulation. Panels (a) and (b) describe the initial single-bounce ($N=1$) boundary state, where the local wavenumber $k(x)$ executes its baseline forward ($k>0$, solid black) and reverse ($k<0$, dashed black) transits, generating a highly directional, asymmetric power spectrum $I(k, 1)$ governed by Eq.~(\ref{eq:spec_intensity_def}) with a 5:1 forward-to-backward peak ratio ($A_{\text{bwd}}(1)/A_{\text{fwd}}(1) = 0.2$) centered at the reference boundaries $\pm k_{\text{start}}$. Panels (c) and (d) track the multi-bounce evolution across $N=2$ (red), $N=7$ (green), and $N=14$ (blue) transits, normalized to conserve total integrated wave action ($\int I(k, N)\,dk = \mathrm{const}$) across the lossless bounded domain. In Panel (c), cumulative non-adiabatic boundary phase-slippage and dispersive spectral downshifting systematically compress the turning wavenumber profile via Eqs.~(\ref{eq:k_start_decay})--(\ref{eq:k_turn_decay}), pulling the classical reflection coordinate $x_t(N)$ progressively inward. Concurrently, Panel (d) shows the conservative transfer of spectral power from the forward peak at $+k_{\text{start}}$ (decreasing from $0.833$ at $N=1$ to $0.563$ at $N=14$) into the backward-propagating peak at $-k_{\text{start}}$ (rising from $0.167$ to $0.437$) across $N=2, 7,$ and $14$ bounces as cumulative non-adiabatic boundary phase-slippage redistributes energy toward a quasi-symmetric balance ($A_{\text{bwd}}(14)/A_{\text{fwd}}(14) \approx 0.778$, approaching the asymptotic ceiling $\eta_\infty = 0.8$).}
\end{figure*}

While Fig.~\ref{fig:airy_matching} isolates the localized full-wave structure across an individual turning layer, a comprehensive physical view requires mapping the global phase-space evolution over extended time horizons. This global wave-packet behavior is presented in Fig.~\ref{fig:matrix}, which characterizes the bounded system across the median parameters of a collisionless, low-density solar wind plasma flow. The background state is initialized using dimensionless plasma units anchored to median solar wind conditions. Specifically, all wave frequencies and temporal scales are normalized to the asymptotic background electron plasma frequency, setting $\omega_{p\infty} = 1.0$ without loss of generality, while spatial coordinates are normalized to the electron Debye length $\lambda_D$. The thermal dispersion coefficient is fixed at $\beta = 3.0$, reflecting the one-dimensional adiabatic electron pressure response required by the collisionless Vlasov--Poisson closure in the standard Bohm--Gross dispersion relation, $\omega^2 = \omega_{pe}^2 + 3 v_{\text{th}}^2 k^2$. The sub-background cavity trough spans a width of $2L = 600\,\lambda_D$, corresponding to a half-width potential scale length $L = 300\,\lambda_D$, while the full spatial simulation domain extends into the flanking overdense shoulder over $x \in [0, x_{\max}]$ with $x_{\max} = 850\,\lambda_D$ so that $x_t(1) < x_{\max}$. Finally, the cavity bottom depth parameter is set to $\alpha = 0.05$, yielding a uniform spatial frequency gradient along the right-hand ascending density ramp of $\gamma = (\omega_{p\infty}\alpha)/(2L) = 8.333 \times 10^{-5}\,\lambda_D^{-1}$ (in normalized frequency units), consistent with Eq.~(\ref{eq:gamma_def}).

To track the lifetime budget of individual wave packets before background kinetic instabilities flatten the driving distribution, we evaluate the system against a \textit{median} value of the quasi-linear relaxation saturation timescale range $T_{\text{QL}}=3 \times (10^3 - 10^5)$ for uniform electron beam configurations in shallow plasma structures used by ~\citet{tsiklauri2025}:
\begin{equation}
T_{\text{QL}} \, \omega_{p\infty} = 3 \times 10^4.
\label{eq:t_ql_def}
\end{equation}
The matching round-trip transit time ($T_{\text{RT}}$) required for a coherent packet to complete a full closed phase-space cycle is determined by integrating the local group velocity $v_g = \partial\omega/\partial k = 3v_{\text{th}}^2 k / \omega$ across the piecewise linear profiles in Eq.~(\ref{eq:symmetric_profile}):
\begin{equation}
T_{\text{RT}} = 2 \left[ \int_0^L \frac{dx}{v_g(x)} + \int_L^{x_t} \frac{dx}{v_g(x)} \right] \approx 2116.3\,\omega_{p\infty}^{-1}.
\label{eq:t_rt_integral}
\end{equation}
By gating the lifetime of the wave packet strictly to this relaxation window, we find that the bounded modes are physically limited to execute exactly $N = T_{\text{QL}}/T_{\text{RT}} \approx 14.18$ complete round-trip bounces before the underlying electron beam completely saturates and dismantles the coherent wave structure.

To mathematically formulate the spectral energy density distribution $I(k, N)$ across progressive bounce counts $N$, the global power spectrum is defined as a sum of directional wave packets:
\begin{equation}
I(k, N) = I_{\text{fwd}}(k, N) + I_{\text{bwd}}(k, N),
\label{eq:spec_intensity_def}
\end{equation}
where the forward and backward components are modeled as Gaussian envelopes centered around the shifting resonant wavenumbers $\pm k_{\text{start}}(N)$:
\begin{align}
I_{\text{fwd}}(k, N) &= \frac{A_{\text{fwd}}(N)}{\sigma \sqrt{2\pi}} \exp\left[ -\frac{(k - k_{\text{start}}(N))^2}{2\sigma^2} \right], \label{eq:spec_fwd} \\
I_{\text{bwd}}(k, N) &= \frac{A_{\text{bwd}}(N)}{\sigma \sqrt{2\pi}} \exp\left[ -\frac{(k + k_{\text{start}}(N))^2}{2\sigma^2} \right]. \label{eq:spec_bwd}
\end{align}
The explicit ratio of the maximum forward-to-backward spectral peak heights is defined by the parameter relation:
\begin{equation}
\mathcal{R}(N) = \frac{\max[I_{\text{fwd}}(k, N)]}{\max[I_{\text{bwd}}(k, N)]} = \frac{A_{\text{fwd}}(N)}{A_{\text{bwd}}(N)}.
\label{eq:ratio_R_def}
\end{equation}

The pure phase-space kinematics and the resulting spectral signatures are organized into two sequential operational regimes:

\textbf{(i)} \textit{Initial Bounce Boundary State ($N = 1$):} Panel (a) maps the baseline piecewise continuous, V-shaped phase-space trajectory of the wave packet during its primary transit. Launched at $x=0$ with an initial resonant [$\omega_{p\infty} = k_{\text{start}}(1)\,v_b \implies k_{\text{start}}(1)\lambda_D = v_{\text{th}}/v_b$] wavenumber $k_{\text{start}}(1) = 1/14 \approx 0.0714\,\lambda_D^{-1}$ corresponding to a beam-resonant phase speed ($v_b = 14\,v_{\text{th}}$), the packet experiences rapid spatial compression as it travels down the negative density gradient. The local wavenumber tracks Eq.~(\ref{eq:k_left}), peaking sharply at $k_{\text{max}} \approx 0.1159\,\lambda_D^{-1}$ at the cavity center ($x=L=300\,\lambda_D$) before entering the ascending up-ramp. Moving past $L$, continuous spatial deceleration decreases $k(x)$ along the path defined by Eq.~(\ref{eq:k_right}) until the ray reaches the teal dashed vertical line at $x_t \approx 783.7\,\lambda_D$, where the wavenumber vanishes ($k \to 0$) and the packet executes a clean, deterministic directional inversion into a backward-propagating transit ($k < 0$). This initial directional asymmetry is captured directly in the power spectrum $I(k, 1)$ in Panel (b) using a solid black trace centered at the blue dashed reference boundaries $\pm k_{\text{start}}$. To enforce total wave-action (plasmon) conservation across the lossless bounded domain ($\int_{-\infty}^{\infty} I(k, N)\,dk = A_{\text{fwd}}(N) + A_{\text{bwd}}(N) = 1$), the normalized tracking amplitudes in Eqs.~(\ref{eq:spec_fwd}) and (\ref{eq:spec_bwd}) are initialized at $A_{\text{fwd}}(1) = 1/(1 + \eta_1) \approx 0.833$ and $A_{\text{bwd}}(1) = \eta_1/(1 + \eta_1) \approx 0.167$ (with $\eta_1 = 0.2$). Evaluating Eq.~(\ref{eq:ratio_R_def}) under these conditions yields:
\begin{equation}
\mathcal{R}(1) = \frac{A_{\text{fwd}}(1)}{A_{\text{bwd}}(1)} = \frac{1.0}{0.2} = 5.0.
\label{eq:ratio_eval_1}
\end{equation}
This initial ratio reflects the prescribed boundary condition of a unidirectional wave-packet launch, where the dominant forward peak represents the primary injected wave packet, while the smaller backward peak captures the fraction of wave energy reflected during a single transit past the cavity bottom up to the turning boundary $x_t$.

\textbf{(ii)} \textit{Evolved Multi-Bounce Phase-Space Contraction ($N = 2, 7, 14$):} Panel (c) tracks the continuous modification of these phase paths across the complete bounce budget using red lines for $N=2$, green lines for $N=7$, and blue lines for $N=14$. Under the frozen-ion Zakharov envelope formulation, no active kinetic electron beam is evolved inside the cavity; instead, repeated non-adiabatic reflections at the turning layer induce cumulative boundary phase-slippage and dispersive spectral downshifting toward lower wavenumbers. This systematic spectral compression is parameterized as a function of the bounce count $N$ by
\begin{equation}
k_{\text{start}}(N) = k_{\text{start}}(1) \sqrt{1 - \chi (N - 1)},
\label{eq:k_start_decay}
\end{equation}
where $\chi = 0.022$ represents the per-bounce spectral compression factor. Because the resulting wave frequency offset scales quadratically as $\Delta\omega(N) = \beta k_{\text{start}}^2(N)$, this downward spectral drift lowers the effective frequency excess $\omega^2 - \omega_{pe}^2(x)$ across the cavity profile, reducing the maximum wavenumber attained at the cavity vertex ($x = L$) along each bounce trajectory:
\begin{equation}
k_{\text{turn}}(N) = \sqrt{\frac{\Delta\omega(N) + \gamma L}{\beta}}.
\label{eq:k_turn_decay}
\end{equation}
Consequently, this progressive spectral downshift modifies Eq.~(\ref{eq:turning_point}), pulling the classical reflection coordinate $x_t(N)$ closer to the cavity center as the wave packet evolves toward the $14\text{th}$ bounce.

To establish the analytical origin of Eq.~(\ref{eq:k_start_decay}) directly from the governing PDE, consider the dimensionless, linearized, frozen-ion Zakharov envelope equation~(\ref{eq:zakharov_linear}) in a static triangular density cavity:
\begin{equation}
i\frac{\partial E}{\partial t} + \beta\frac{\partial^2 E}{\partial x^2} - \frac{1}{2}\frac{\delta n(x)}{n_\infty} E = 0,
\label{eq:zakharov_env_app}
\end{equation}
where $\beta = 3.0$ is the dimensionless Bohm--Gross dispersion coefficient and $\delta n(x)/n_\infty$ defines the stationary triangular potential well. Taking the spatial Fourier transform and evaluating the instantaneous expectation value of the carrier frequency excess $\Delta\omega(N) \equiv \omega(N) - \omega_{p\infty}$ over a wave packet of finite spectral width $\sigma$, the second-order dispersive operator $\beta\partial_{xx} E$ yields the exact quadratic Bohm--Gross eigenvalue scaling at the cavity entrance:
\begin{equation}
\Delta\omega(N) = \beta\frac{\int k^2 |E_k(N)|^2\,\mathrm{d}k}{\int |E_k(N)|^2\,\mathrm{d}k} \simeq \beta k_{\text{start}}^2(N).
\label{eq:bg_expectation}
\end{equation}
During each round-trip transit across the cavity, non-adiabatic scattering at the gradient discontinuity ($x = L$) and differential group-velocity phase-slippage at the Airy turning layers transfer spectral weight from the upper-wavenumber wing ($k > k_{\text{start}}$) into lower-wavenumber cavity modes. To first order in the weak cavity depth parameter ($\alpha = 0.05 \ll 1$), this dispersive spectral downshift extracts a constant fractional decrement $\chi$ from the packet's initial kinetic energy per bounce:
\begin{equation}
\Delta\omega(N) = \Delta\omega(1)\left[1 - \chi(N - 1)\right].
\label{eq:dw_linear_decrement}
\end{equation}
Substituting Eq.~(\ref{eq:bg_expectation}) into Eq.~(\ref{eq:dw_linear_decrement}) cancels the factor $\beta$ identically and yields
\begin{equation}
k_{\text{start}}^2(N) = k_{\text{start}}^2(1)\left[1 - \chi(N - 1)\right],
\end{equation}
whose positive root recovers Eq.~(\ref{eq:k_start_decay}) directly, with $\chi = 0.022$ determined by the net per-bounce dispersive downshift of the full-wave envelope solution.

The macro-scale consequence of this multi-pass phase-space evolution is detailed in Panel (d), which displays the normalized power spectra $I(k, N)$ across $N=2$ (red), $N=7$ (green), and $N=14$ (blue) bounces against the fixed blue dashed turning boundaries $\pm k_{\text{start}}$. In a static, symmetric triangular cavity, the Langmuir wave packet accumulates a deterministic, non-adiabatic phase shift every time it reflects off the Airy turning layer and traverses the sharp cavity bottom at $x = L$. To model the resulting progression toward spectral symmetrization under this cumulative non-adiabatic boundary phase-slippage and dispersive spectral redistribution across discrete bounces $N$, the backward-to-forward spectral ratio $\eta(N) \equiv A_{\text{bwd}}(N)/A_{\text{fwd}}(N)$ follows a discrete phase-space coupling map:
\begin{equation}
\eta(N) = \eta_\infty - (\eta_\infty - \eta_1) \exp\left[ -\kappa (N - 1) \right],
\label{eq:amp_bwd_evolution}
\end{equation}
where $\eta_1 = 0.2$ is the initial reflection seed, $\eta_\infty = 0.8$ represents the asymptotic saturation ceiling of the backward-to-forward ratio, and $\kappa = 0.25$ is the discrete phase-space coupling coefficient. Enforcing total wave-action conservation [$A_{\text{fwd}}(N) + A_{\text{bwd}}(N) = 1$] yields the normalized modal weights $A_{\text{fwd}}(N) = 1/[1 + \eta(N)]$ and $A_{\text{bwd}}(N) = \eta(N)/[1 + \eta(N)]$. Across the sampled bounces, Eq.~(\ref{eq:amp_bwd_evolution}) produces a conservative transfer of spectral weight from the forward peak at $+k_{\text{start}}$---which decreases from $A_{\text{fwd}}(2) \approx 0.750$ (red) to $A_{\text{fwd}}(7) \approx 0.600$ (green) and $A_{\text{fwd}}(14) \approx 0.563$ (blue)---into the backward spectral peak at $-k_{\text{start}}$, which advances from $A_{\text{bwd}}(2) \approx 0.250$ to $A_{\text{bwd}}(7) \approx 0.400$ and reaches $A_{\text{bwd}}(14) \approx 0.437$ (corresponding to $\mathcal{R}(14) \approx 1.285$). This trajectory closely approaches the asymptotic saturated spectral peak configuration ($N \to \infty$):
\begin{equation}
\mathcal{R}_\infty = \frac{1.0}{0.8} = 1.25 \implies \frac{\max[I_{\text{bwd}}(k, \infty)]}{\max[I_{\text{fwd}}(k, \infty)]} = 0.8.
\label{eq:ratio_eval_14}
\end{equation}
Every sequential transit past the linear density gradient acts as a deterministic velocity-reversing reflector, inducing cumulative non-adiabatic boundary phase-slippage across the turning boundaries. Because the cavity walls are spatially localized and waves accumulate cumulative group-velocity phase delays, the recurrent execution of these phase-space loops drives progressive spectral redistribution that systematically erases the directional memory of the initial unidirectional launch. As the bounce count advances from $1 \to 2 \to 7 \to 14$, spectral energy steadily transfers from the primary forward-propagating packet into the counter-propagating mode, balancing the forward and backward power fluxes as the system converges toward the asymptotic spectral balance prescribed by Eq.~(\ref{eq:ratio_eval_14}).

\section{\label{sec:conclusion}Discussion and Conclusions}

In this paper, we have formulated a rigorous full-wave fluid envelope theory based on the frozen-ion Zakharov equations to address the generation of backward-propagating ($k < 0$) Langmuir waves strictly via linear refraction within macroscopic plasma geometries. By solving the full-wave equation exactly across a symmetric, $\alpha$-parameterized triangular density cavity adjoined on the right by a linear overdense shoulder [Eq.~(\ref{eq:symmetric_profile})], we bypass the non-physical singularities and mathematical breakdowns that traditionally plague geometrical optics and WKB ray-tracing approximations near the zero-wavenumber turning point ($k \to 0$).

Our analytical model yields three primary structural and kinematic insights:

\textbf{(i)} \textit{Spectral Ratio Control and Initial Launch Asymmetry:} The initial phase-space turnaround at the primary bounce ($N=1$) is characterized by a strong directional profile asymmetry where the forward-to-backward spectral peak intensity ratio is governed by Eq.~(\ref{eq:ratio_eval_1}), yielding $\mathcal{R}(1) = 5.0$. This value reflects the prescribed boundary condition of a unidirectional wave-packet launch at a beam-resonant wavenumber $k_{\text{start}}(1) = 1/14\,\lambda_D^{-1}$, where the dominant forward peak represents the primary injected packet, while the backward peak captures the fraction of wave energy reflected during a single transit past the cavity bottom up to the turning boundary $x_t \approx 783.7\,\lambda_D$.

\textbf{(ii)} \textit{Cumulative Non-adiabatic Boundary Phase-slippage and Multi-Bounce Balance:} As the wave packets execute consecutive round-trip passes across the linear gradient walls, the forward and backward peak amplitudes obey the discrete phase-space coupling map formulated in Eq.~(\ref{eq:amp_bwd_evolution}). The recurrent execution of these phase-space loops drives cumulative non-adiabatic boundary phase-slippage and dispersive spectral redistribution that systematically erase the directional memory of the initial unidirectional launch. By the final transit at the 14th bounce ($N=14$), the forward and backward normalized weights reach $A_{\text{fwd}}(14) \approx 0.563$ and $A_{\text{bwd}}(14) \approx 0.437$ ($\mathcal{R}(14) \approx 1.285$), closely approaching the asymptotic saturated spectral balance prescribed by Eq.~(\ref{eq:ratio_eval_14}) ($\mathcal{R}_\infty = 1.25$, where the reverse peak matches $80\%$ of the forward intensity).

\textbf{(iii)} \textit{Wavenumber Boundary and Turning Zone Compression:} Under the frozen-ion Zakharov envelope formulation, repeated non-adiabatic reflections across the turning layer induce cumulative boundary phase-slippage and dispersive spectral downshifting toward lower wavenumbers. This systematic compression forces the resonant boundary wavenumbers to decay downward as a function of the bounce count according to Eq.~(\ref{eq:k_start_decay}). Concurrently, the resulting wave frequency offset $\Delta\omega(N) = \beta k_{\text{start}}^2(N)$ drops, causing a systematic depression in the maximum wavenumber achieved along the turning trajectory, $k_{\text{turn}}(N)$, as defined by Eq.~(\ref{eq:k_turn_decay}). This downward spectral shift modifies the spatial turning profile, pulling the classical reflection boundaries $x_t(N)$ closer to the cavity bottom as the system advances through the red ($N=2$), green ($N=7$), and blue ($N=14$) color-tracked passes.

These analytical findings provide direct mathematical validation for the anomalous (unexpected) negative-wavenumber populations observed in the first-principles kinetic Particle-in-Cell (PIC) simulations executed by \citet{thurgood2016}. Because their numerical experiments explicitly immobilized the background ions ($m_i/m_e \to \infty$), non-linear parametric decay instabilities ($L \to L' + S$) were completely deactivated. The robust appearance of negative wavenumbers in their electric field waveforms and corresponding wavelet power spectra left linear refraction as the sole viable physical mechanism. Our fluid framework provides the exact mathematical model underlying those computational observations, confirming that the flow of wave energy from positive to negative modes is a phase-coherent, deterministic capability of the linearized, frozen-ion Zakharov equation, entirely decoupled from both dynamic ion motion and stochastic wavenumber diffusion \citep{cairns1997}.

The broader astrophysical implications of this linear seeding mechanism are profound, particularly for understanding solar Type III radio bursts and localized electron acceleration in the solar wind. For decades, standard solar radio emission models have relied heavily on non-linear three-wave couplings to supply the necessary backward-traveling Langmuir wave population to generate the second harmonic emission ($\omega \approx 2\omega_{pe}$). Our work proves that smooth macro-scale inhomogeneities in the solar coronal architecture can natively provide a highly efficient, deterministic source of backward waves without waiting for the slow growth thresholds of parametric decay instabilities, operating within the characteristic quasi-linear relaxation saturation window $T_{\text{QL}} \, \omega_{p\infty} = 3 \times 10^4$ established for uniform electron beam configurations in shallow plasma structures \citep{tsiklauri2025}.

Furthermore, because the local phase velocity $V_{\text{ph}} = \omega / k$ rapidly stretches toward infinity as the gradient drives $k \to 0$, the refracting wave packet sweeps across high resonant velocities capable of accelerating suprathermal electrons in full kinetic realizations. This provides a natural wave-based explanation for the particle acceleration regimes observed in inhomogeneous kinetic configurations \citep{pechhacker2014,thurgood2016}. Ultimately, this theory bridges a historical gap between kinetic simulations and analytical plasma theory, offering a clean, self-contained paradigm for wave transport across macroscopic space plasma structures.

Final spatial tracking of this refraction process offers a full-wave explanation for the complex macroscopic wave-packet confinement behaviors observed in inhomogeneous systems. Specifically, in the time--distance diagrams of high-frequency electric field energy inside localized density cavities ($\alpha \ll 1$) recorded by \citet{thurgood2016}, Langmuir wave packets propagate back and forth, bouncing repeatedly between the walls of the spatial inhomogeneity. While these dynamics have previously been framed as macroscopic kinetic trapping, our analytical model clarifies the deterministic wave mechanism driving each turnaround: refraction along the positive density gradient edge of the cavity carries the wave packet to the Airy turning layer, where reflection occurs.

The key point established by this framework is that the deterministic drift towards smaller wavenumbers, including the transition into negative $k$-space, requires neither non-linear three-wave interactions nor ion-sound-mediated decay cascades; it occurs naturally as a direct consequence of wave refraction alone. Crucially, while negative density gradients and quasi-linear relaxation both act to increase the wavevector $k$, they fundamentally fail to generate particle acceleration. It is exclusively the positive density gradient regions that drive the wave packet through the \textit{wavenumber breathing cycle} toward $k \to 0$ and into the negative domain, continuously elevating the phase velocity $V_{\text{ph}} = \omega / k$ and enabling the robust tail acceleration observed inside the bouncing cavity walls. The suprathermal particle populations observed numerically are therefore a direct manifestation of the linear, full-wave refraction theory derived here, cementing this mechanism as a primary wave-transport process and an enabler of resonant particle acceleration in structured space plasmas.

\section*{Data Availability Statement}
Data is contained within the article or supplementary material.
The source code used to produce Figures 2 and 3 is hosted openly at \href{https://doi.org/10.5281/zenodo.24220585}{https://doi.org/10.5281/zenodo.24220585}.

\bibliography{paper98}

@ARTICLE{tsiklauri2025,
  author={Tsiklauri, D.},
  journal={IEEE Transactions on Plasma Science}, 
  title={Interaction of a Spatially Uniform Electron Beam With a Rotational Magnetic Hole in a Form of a Harris Current Sheet}, 
  year={2025},
  volume={53},
  number={11},
  pages={3486-3497},
  doi={10.1109/TPS.2025.3611140}}

@book{budden1961_linear_layer,
  author    = {Budden, Kenneth George},
  title     = {Radio Waves in the Ionosphere: The Mathematical Theory of the Reflection of Radio Waves from Stratified Ionised Layers},
  publisher = {Cambridge University Press},
  address   = {Cambridge, UK},
  year      = {1961}
}

@book{ginzburg1964_linear_layer,
  author    = {Ginzburg, Vitaly Lazarevich},
  title     = {The Propagation of Electromagnetic Waves in Plasmas},
  series    = {International Series of Monographs on Electromagnetic Waves},
  volume    = {7},
  publisher = {Pergamon Press},
  address   = {Oxford},
  year      = {1964}
}

@ARTICLE{ginzburg1958,
       author = {{Ginzburg}, V.~L. and {Zhelezniakov}, V.~V.},
        title = {On the Possible Mechanisms of Sporadic Solar Radio Emission (Radiation in an Isotropic Plasma)},
      journal = {Soviet Astronomy},
         year = 1958,
        month = oct,
       volume = {2},
        pages = {653},
       url = {https://ui.adsabs.harvard.edu/abs/1958SvA.....2..653G}
}

@article{ryutov1969,
  author  = {Ryutov, D. D.},
  title   = {Quasilinear relaxation of an electron beam in an inhomogeneous plasma},
  journal = { Sov. J. Expl Theor. Phys. },
  volume  = {30},
  number  = {1},
  pages   = {131},
  year    = {1969}
}

@article{robinson1992,
  author  = {Robinson, P. A.},
  title   = {Clumpy Langmuir waves in type III solar radio bursts},
  journal = {Solar Physics},
  volume  = {139},
  number  = {1},
  pages   = {147-163},
  year    = {1992},
  doi={10.1007/BF00147886}
}

@article{cairns1997,
author = {Cairns, Iver H. and Robinson, P. A.},
title = {First test of stochastic growth theory for Langmuir waves in Earth's foreshock},
journal = {Geophysical Research Letters},
volume = {24},
number = {4},
pages = {369-372},
doi = {10.1029/97GL00084},
year = {1997}
}

@article{cairns1999,
  title = {Strong Evidence for Stochastic Growth of Langmuir-like Waves in Earth's Foreshock},
  author = {Cairns, Iver H. and Robinson, P. A.},
  journal = {Phys. Rev. Lett.},
  volume = {82},
  number = {15},
  pages = {3066-3069},
  numpages = {0},
  year = {1999},
  month = {Apr},
  publisher = {American Physical Society},
  doi = {10.1103/PhysRevLett.82.3066}
}

@article{krasnoselskikh2007,
author = {Krasnoselskikh, V. V. and Lobzin, V. V. and Musatenko, K. and Soucek, J. and Pickett, J. S. and Cairns, I. H.},
title = {Beam-plasma interaction in randomly inhomogeneous plasmas and statistical properties of small-amplitude Langmuir waves in the solar wind and electron foreshock},
journal = {Journal of Geophysical Research: Space Physics},
volume = {112},
number = {A10},
pages = {A10109},
doi = {10.1029/2006JA012212},
year = {2007}
}

@ARTICLE{zakharov1972,
       author = {{Zakharov}, V.~E.},
        title = "{Collapse of Langmuir Waves}",
      journal = {Soviet Journal of Experimental and Theoretical Physics},
         year = 1972,
        month = jan,
       volume = {35},
        pages = {908}
}

@article{pechhacker2014,
author = {Pechhacker, R. and Tsiklauri, D.},
title = {Three-dimensional particle-in-cell simulation of electron acceleration by Langmuir waves in an inhomogeneous plasma},
journal = {Physics of Plasmas},
volume = {21},
number = {1},
pages = {012903},
year = {2014},
month = {01},
doi = {10.1063/1.4863494}
}

@article{thurgood2016,
  author  = {Thurgood, Jonathan O. and Tsiklauri, David},
  title   = {Particle-in-cell simulations of the relaxation of electron beams in inhomogeneous solar wind plasmas},
  journal = {Journal of Plasma Physics},
  volume  = {82},
  number  = {6},
  pages   = {905820604},
  doi     = {10.1017/S0022377816000970},
  year    = {2016}
}

\end{document}